\documentclass[floatfix,%
 reprint, 
 amsmath,amssymb,
 aps,
pra,
]{revtex4-2}
\usepackage{graphicx}
\usepackage{dcolumn}
\usepackage{bm}
\usepackage{amsmath, amssymb, braket, multirow, booktabs, array}

\usepackage{xcolor}

\DeclareMathOperator{\Tr}{Tr}

\begin{document}

\title{Robust single-shot parity measurement of a bosonic mode}

\author{Joseph M. Ryan}
\email{Contact author: joseph.ryan@duke.edu}
\author{Bahaa Harraz}
\author{Keqin Yan}
\author{Vivian Ni Zhang}
\author{Yichao Yu}
\author{Christopher Monroe}
\author{Alexander Kozhanov}
\author{Crystal Noel}
\affiliation{Duke Quantum Center, Department of Electrical and Computer Engineering and Department of Physics, Duke University, Durham, NC 27708, USA}%

\date{\today}

\begin{abstract}
Parity measurements of bosonic modes enable direct sampling of Wigner functions, quantum-enhanced displacement sensing, and measurement-based preparation of nonclassical states.
We design a robust single-shot method that maps the parity of an oscillator onto a qubit using phase-modulated resonant sideband pulses, and find its quantum speed limit.
Unlike existing trapped-ion parity-readout schemes, which rely on dispersive shifts or an auxiliary motional mode, our protocol drives the resonant first sideband and uses its exact matrix elements, making it possible to create faster, less complex mappings that do not rely on the Lamb-Dicke approximation.
We experimentally demonstrate the method on one motional mode of a single trapped ion, where motional heating at the independently measured rate reproduces the measured parity contrast without fitted parameters.
These mappings can be used as the basis for an $i\mathrm{SWAP}^{\dagger}$ between spins and the parity bit of an oscillator, as well as enabling SNAP gates and multimode joint-parity measurements.
\end{abstract}

\maketitle

\section{Introduction}\label{sec:intro}
The internal states and the motional modes of trapped ions form hybrid quantum systems consisting of coupled qubit spin states and bosonic oscillator registers~\cite{Wineland_Monroe_RevModPhys}.  Such systems support bosonic quantum simulation and hybrid qubit-oscillator algorithms~\cite{Whitlow2023, Valahu2023, Liu_2026}, quantum-enhanced sensing~\cite{Wolf_2019, Deng_2024, Tan_2025_displacement_sensing}, and bosonic error-correcting codes~\cite{Fluhmann2019, Hastrup_2022, Putterman2025}.
Laser fields drive the Jaynes-Cummings and anti-Jaynes-Cummings interactions, which exchange excitations between the qubit and the oscillator~\cite{roos_thesis}.  Driving these interactions simultaneously generates a spin-dependent force~\cite{Monroe_cat_1996, Wineland_Monroe_RevModPhys}.  Together with qubit rotations, these interactions give universal coherent control of the hybrid system~\cite{Eberly_1996, Lloyd_1999, Keyl_2014, Srinivas_2021, Liu_2021, Liu_2026}.

Oscillator measurement is achieved by first mapping the relevant oscillator states to the qubit state, which is subsequently measured via state-dependent ion fluorescence.  Fock-state populations can be inferred using sideband Rabi oscillations~\cite{Leibfried_1996, Meekhof_1996, Wineland_Monroe_RevModPhys}, and spin-dependent displacements sample the symmetric characteristic function, from which the Wigner function follows by Fourier transformation~\cite{Fluhmann2020}.  
These examples are ensemble measurements, assembled from many repetitions of the experiment. Feedback, error correction, and measurement-based state preparation, however, act on the outcome of an individual measurement and on the post-measurement state, and therefore require single-shot measurements. 

\begin{figure}[t]
    \centering
    \includegraphics[width=1\linewidth]{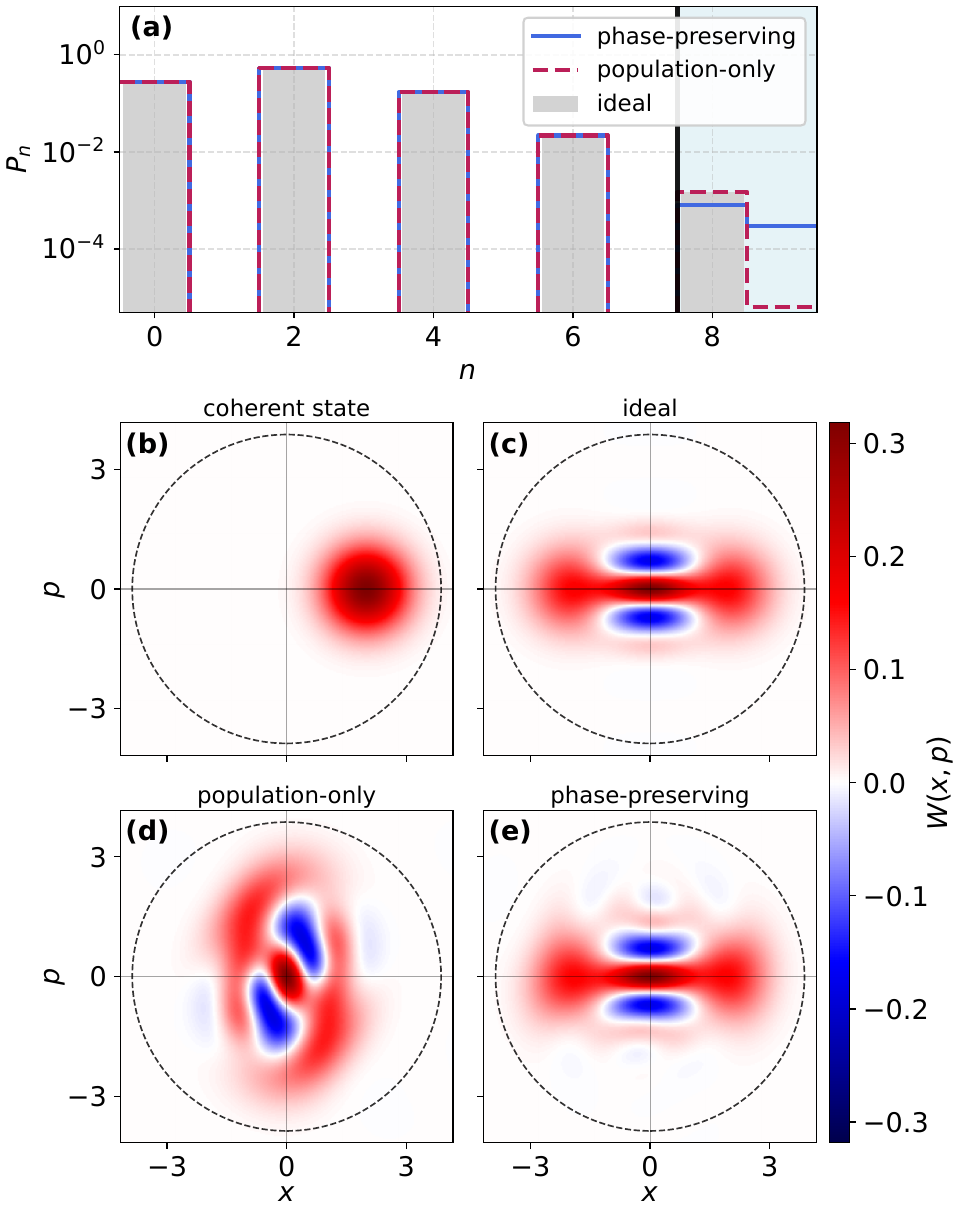}
    \caption{Numerical illustration of phase-preserving and population-only measurements of an input coherent state $\ket{\gamma=1.4}$, using sequences with $M=7$.  All panels after the measurement are conditioned on an even parity outcome.  (a)~Normalized conditional Fock-state populations $P_n$ for both sequence classes, compared with the ideal even-parity projection.  Shading marks $n>M$, where the sequence is unconstrained.  (b)~The Wigner function of the input state.  (c)-(e)~The corresponding Wigner functions after the measurement: ideal (c), population-only (d) and phase-preserving (e).  The phase-preserving sequence reproduces the even cat, while the population-only sequence returns the correct distribution with uncontrolled phases.  The slight differences between~(c)~and~(e)~arise from the unconstrained pulse response for $n>M$.  The dashed circle, $x^2+p^2=2M+1$, is the classical turning-point circle associated with the Fock state $n=M$.}
    \label{fig:classes}
\end{figure}

One of the most useful bosonic observables is the parity of an oscillator mode,
\begin{equation}
    \hat\Pi=(-1)^{\hat n},
\end{equation}
where $\hat n=\hat a^\dagger\hat a$ is the number operator.  
Using parity measurements combined with displacements, one can sample the Wigner function directly~\cite{Royer_1985, Leibfried_1996, Schuster_2024}
or prepare cat (Fig.~\ref{fig:classes}), Gottesman-Kitaev-Preskill (GKP), and squeezed states~\cite{lin_2026_Parity_state_creation}.
Parity measurement enables quantum-enhanced displacement and phase sensing with nonclassical reference states~\cite{Tan_2025_displacement_sensing, Wolf_2019, Deng_2024}.  
Oscillator parity is also an error syndrome in several bosonic codes, such as cat codes~\cite{Schoelkopf_2016, Hastrup_2022, Regent_2023, Liang_2017, Gorshkov_2024, Putterman2025}.

Single-shot parity measurement is well established in cavity QED~\cite{Haroche_1992, Davidovich_1997, Haroche_2002} and has more recently been implemented with trapped ions.  The dispersive cavity-qubit interaction $\hat H_{\rm disp}=\hbar\chi\hat n\hat\sigma_z/2$, parametrized by the qubit frequency shift per photon, $\chi$, maps parity onto the qubit after an interaction time $t=\pi / \chi$.
In trapped ions, this interaction can be generated dispersively using detuned sideband or spin-dependent-force drives~\cite{Srinivas_2021, Choi_2026}.  
Another trapped-ion approach to parity measurement uses a spin-dependent beam-splitter interaction between two motional modes for single-shot parity measurement and multimode Wigner tomography, but it requires a second, spectrally resolvable mode~\cite{Gan_2020, Jeon_2025}. 
These trapped-ion interactions are weak effective couplings of second order in the Lamb-Dicke parameter, $\eta$.  
The dispersive interaction is further suppressed by the large detuning required to avoid real spin-motion exchange, and its shift is linear in the phonon number only to lowest order in $\eta^2 n$.

Here, we demonstrate a single-shot parity measurement by driving the resonant Jaynes-Cummings interaction to map the oscillator parity onto the qubit state. We design composite pulse sequences using quantum signal processing~\cite{Chuang_2016, Chuang_2021, Liu_2021, Liu_2026, majumdar2026analyticapproachquantumcontrol, mallweger2024motional, ryan2025}.  Subsequently measuring the qubit produces a single-shot parity outcome.  The pulse design uses the exact sideband matrix elements rather than their Lamb-Dicke approximation and therefore remains applicable outside the Lamb-Dicke regime, provided that the sidebands remain spectrally resolved.
Resonant exchange enables shorter parity mappings than dispersive mappings at the same carrier Rabi frequency, as illustrated by the comparison in Sec.~\ref{sec:dispersive}.
We derive analytic conditions for parity mapping and for robustness to pulse-area error, together with a lower bound on the pulse duration. 

We design two classes of parity mappings for different applications (Fig.~\ref{fig:classes}).  Population-only mappings produce qubit measurement outcome probabilities according to the oscillator parity, but can imprint number-dependent phases on the post-measurement oscillator state; they suffice for Wigner-function sampling and displacement sensing, where only the parity outcome is used and the state is discarded.  
We experimentally verify the population-only mapping on a single $^{171}\mathrm{Yb}^{+}$ ion and characterize its response on prepared Fock states.
Phase-preserving mappings reproduce the ideal parity projection and enable use of the mapping as a coherent gate. 
A single phase-preserving mapping acts as an $i\mathrm{SWAP}^{\dagger}$ between the qubit and the parity bit of the oscillator.  Two phase-preserving mappings in succession realize a parity-dependent phase gate, which is a special case of a selective number-dependent arbitrary phase (SNAP) gate~\cite{Heeres_2015, Krastanov_2015}.  We show that applying this mapping to several modes, interleaved with carrier rotations, measures their joint parity (Sec.~\ref{sec:outlook} and App.~\ref{appendix:multimode}).

\section{Parity mapping}

The two classes of mapping are implemented with the Jaynes-Cummings (red sideband, RSB) interaction between the qubit and a single oscillator mode.
The construction could generally be applied to other spin-oscillator systems with interactions that have $n$-dependent couplings, such as atoms or superconducting circuits coupled to cavity modes.
With the spin initialized in $\ket{\downarrow}$, the map should leave it in $\ket{\downarrow}$ for even $n$ and flip it to $\ket{\uparrow}$ for odd $n$, so that a single readout of the spin reports the parity.  We first introduce the interaction and the parametrization of the pulse. We then describe the design constraints for the pulses that implement the mappings and the pulse synthesis methods.

\subsection{Spin-oscillator model}\label{sec:model}

For a trapped ion, a laser field, or the beat note of a pair of Raman beams, tuned to one motional frequency $\omega$ below the qubit resonance drives the RSB interaction, which couples $\ket{\downarrow,n+1}$ to $\ket{\uparrow,n}$ with matrix element
\begin{align}\label{eq:coupling}
    \Omega_{n+1, n} :=&\ -i\,\Omega\bra{n}e^{i\eta(\hat a+\hat a^\dagger)}\ket{n+1}\nonumber\\
     =&\ \Omega e^{-\eta^2/2}\,\eta\sqrt{\frac{1}{n+1}}\, \mathcal{L}^{(1)}_n(\eta^2),
\end{align}
where $\Omega$ is the bare carrier Rabi angular frequency and $\mathcal{L}_n^{(1)}$ is the first associated Laguerre polynomial~\cite{Wineland_Monroe_RevModPhys}.  In the resolved-sideband regime where $\Omega\ll\omega$, we neglect the off-resonant couplings except for the light shifts they induce, which we compensate by detuning the drive (App.~\ref{appendix:off_resonant_coupling}).  The interaction-picture Hamiltonian is then~\cite{roos_thesis}
\begin{align}\label{eq:rsb_hamiltonian}
    \hat H_\text{RSB}(\phi) = \frac{\hbar}{2}\sum_n\Omega_{n+1,n} \left( e^{-i\phi}\ket{\downarrow, n+1}\bra{\uparrow, n} + \text{h.c.}\right),
\end{align}
where $\phi$ is the laser phase.  

The RSB interaction couples $\ket{\downarrow,n}$ only to $\ket{\uparrow,n-1}$.  Each pair of states
\begin{equation}
    \mathcal S_n=\operatorname{Span}\{\ket{\downarrow,n},\ket{\uparrow,n-1}\},\qquad n\geq1,
\end{equation}
therefore evolves as an independent two-level system with Rabi frequency $\Omega_{n,n-1}$.  The state $\ket{\downarrow,0}$ is not driven by this interaction.  An RSB laser pulse acts on every $\mathcal S_n$ simultaneously, although with a different Rabi frequency in each. The design problem is then to find a pulse whose action on all $\mathcal S_n$ produces the parity map.  
We normalize the sideband coupling of $\mathcal S_n$ to that of $\mathcal S_1$,
\begin{equation}
    g_n:=\frac{\Omega_{n,n-1}}{\Omega_{1,0}},
\end{equation}
and use the $\pi$ time of $\mathcal S_1$, $t_\pi=\pi/\Omega_{1,0}$, as the unit of duration.

We construct a composite pulse sequence consisting of $N$ equal-amplitude segments with varying phase.
Each segment $j$ has duration $\tau_j$ and laser phase $\phi_j$ and rotates the state within $\mathcal S_n$ by $R_{\phi_j}( \Omega_{n,n-1}\tau_j)$~\footnote{From~\eqref{eq:rsb_hamiltonian}, $R_\phi(\theta)=\exp[-\tfrac{i\theta}{2}(\cos\phi\,\hat\sigma_x+\sin\phi\,\hat\sigma_y)]$, which is a rotation through angle $\theta$ about the axis $(\cos\phi,\sin\phi,0)$ in the equatorial plane of the Bloch sphere of $\mathcal S_n$, where $\hat\sigma_x$ and $\hat\sigma_y$ are the Pauli matrices in the ordered basis $(\ket{\downarrow,n},\ket{\uparrow,n-1})$.  We use this convention throughout.}.

We define the dimensionless area $a_j=\Omega_{1,0}\tau_j$, so that the rotation angle of segment $j$ in $\mathcal S_n$ is $a_jg_n$.  A sequence of $N$ segments, with phases $\{\phi_j\}$ and areas $\{a_j\}$, lasts $T=(t_\pi/\pi)\sum_j a_j$ and produces an overall rotation
\begin{equation}
\hat U_n=R_{\phi_N}(a_N g_n)\cdots R_{\phi_1}(a_1 g_n)= 
    \begin{pmatrix}
    \alpha_n & -\beta_n^*\\
    \beta_n & \alpha_n^*
    \end{pmatrix}
\label{eq:seq}
\end{equation}
in the ordered basis $(\ket{\downarrow,n},\ket{\uparrow,n-1})$.
We call $\hat U_n$ the response matrix of $\mathcal S_n$.  Starting from $\ket{\downarrow,n}$, the spin flips with probability $|\beta_n|^2$ and stays in $\ket{\downarrow}$ with probability $|\alpha_n|^2$.  
The pulse is designed over the Fock-state range $0\leq n\leq M$.  Since $\ket{\downarrow,0}$ is not coupled to any state, this fixes the response at the $M$ couplings $g_1,\ldots,g_M$, which we call the design nodes~\footnote{The product in~\eqref{eq:seq} remains defined when $g_n$ is replaced by any relative coupling $g$, including values between the design nodes, and the response varies continuously with $g$.  Where we use this continuous response, we write $\hat U$, $\alpha$ and $\beta$ without a subscript; at $g=g_n$ they reduce to $\hat U_n$, $\alpha_n$ and $\beta_n$.  We use this notation because the robustness conditions, where a pulse-area error moves the coupling of $\mathcal S_n$ from $g_n$ to $(1+\epsilon)g_n$, and the duration bound of Sec.~\ref{sec:speed} require $g$ to vary continuously.  Figures~\ref{fig:poponly}(b) and~\ref{fig:phasepres}(b) show this continuous response.}.  

This pulse construction is general and could be applied to create arbitrary oscillator-dependent spin rotations~\cite{Chuang_2021, Liu_2021, majumdar2026analyticapproachquantumcontrol, mallweger2024motional, ryan2025}.  In the following subsections, we focus on the requirements for robust parity mappings.

\subsection{Parity mapping requirements}\label{sec:mapping}
The composite pulse sequence maps oscillator parity onto the qubit if, at every design node, the spin stays in $\ket{\downarrow}$ for even $n$ and flips to $\ket{\uparrow}$ for odd $n$,
\begin{equation}\label{eq:parity_requirements}
    |\alpha_n|=1\ (n\ \mathrm{even}),\quad |\beta_n|=1\ (n\ \mathrm{odd}),\quad 1\le n\le M,
\end{equation}
or equivalently $|\beta_n|=0$ at even nodes and $|\alpha_n|=0$ at odd nodes.  
We call the spin-down and spin-up results the even and odd outcomes, respectively, because they identify the parity of the oscillator before the mapping.
Equation~\eqref{eq:parity_requirements} imposes two real conditions per node, or $2M$ in total, and leaves one phase per subspace unconstrained.  For example, at an even node, setting $\beta_n=0$ constrains the response to be diagonal, $\hat U_n=\mathrm{diag}(e^{i\zeta_n},e^{-i\zeta_n})$.
For an input $\ket{\downarrow}\otimes\sum_{n=0}^{M} c_n\ket n$, the motional state conditioned on the spin-down outcome is therefore $\sum_{n\ \mathrm{even}}c_ne^{i\zeta_n}\ket n$, up to normalization.  
The spin-up branch instead contains $\sum_{n\ \mathrm{odd}}c_n\beta_n\ket{n-1}$, with $|\beta_n|=1$ at the odd nodes.  
Population-only sequences leave these node-dependent phases free.  Phase-preserving sequences fix them to reproduce the ideal even-parity projection on the even nodes and to preserve relative amplitudes on the odd nodes.  
The population-only target requires fewer conditions and admits shorter pulse sequences; the phase-preserving target is useful when the conditional motional state is retained or the mapping is used coherently.  Section~\ref{sec:poponly} treats population-only sequences, which we implement experimentally, and Sec.~\ref{sec:phasepres} treats phase-preserving sequences.

\subsection{Numerical pulse synthesis}\label{sec:synthesis}

A dominant control error in trapped-ion experiments is quasistatic drift of the sideband Rabi frequencies, arising, for example, from laser-intensity fluctuations or fluctuations in the Debye-Waller factors associated with spectator modes~\cite{Monroe_bible_1}.  
These effects rescale the coupling strengths $g_n\to g = (1+\epsilon)g_n$.  Robustness to this error requires the relevant error amplitudes and their derivatives with respect to $\epsilon$ to vanish at each design node to a specified order $r$ and suppresses the error at the design nodes (see Fig.~\ref{fig:poponly}). This robustness generalizes the derivative-cancellation principle underlying robust composite pulses such as BB1 and SK1~\cite{Wimperis_1994, Chuang_2004} to all $M$ subspaces simultaneously.  
We treat pulse-area error because it is an important source of errors in experimental platforms.  Detuning errors, which tilt the rotation axis out of the equatorial plane, could likewise be canceled by a similar procedure, but because this is not a significant source of errors in our system, we do not treat them.  

For the theoretical sequences of Figs.~\ref{fig:classes}, \ref{fig:poponly}, \ref{fig:phasepres}, and \ref{fig:cliff}, we use equal-duration segments, $a_j=a$.  For each segment count $N$, a gradient-based least-squares optimizer determines the phases and the common area $a$ subject to the mapping and robustness conditions, given by~\eqref{eq:rob_pop} (Sec.~\ref{sec:poponly}) for population-only sequences and~\eqref{eq:robust} (Sec.~\ref{sec:phasepres}) for phase-preserving ones.  
We then shorten each solution by reducing $a$ in small steps and re-optimizing the phases at fixed $a$, until the optimizer no longer finds a solution, as illustrated in Fig.~\ref{fig:cliff}.  Failure to find a solution is not a proof of infeasibility, and we do not claim that the sequences found are the shortest possible.  The optimizer starts from random phases, and its cost function includes no smoothness penalty.  Nevertheless, the shortest sequences we find are fairly smooth [Figs.~\ref{fig:poponly}(a) and~\ref{fig:phasepres}(a)], whereas exact solutions of longer duration have much larger phase jumps.  
Exact solutions typically require more control parameters than the number of independent real constraints.
We can reduce the number of phase jumps using variable segment lengths.  
Each segment then contributes both a phase and an area, so that at $M=5$ the six segments of the experimental sequence (Sec.~\ref{sec:experiment}) provide 11 independent parameters (a common phase offset does not change the populations) for the $2M=10$ population-only conditions, whereas the equal-segment sequences we find at a comparable duration ($T\approx5.8\,t_\pi$) have $N=16$.

\section{Population-only mappings}\label{sec:poponly}

\begin{figure}
    \centering
    \includegraphics[width=1\linewidth]{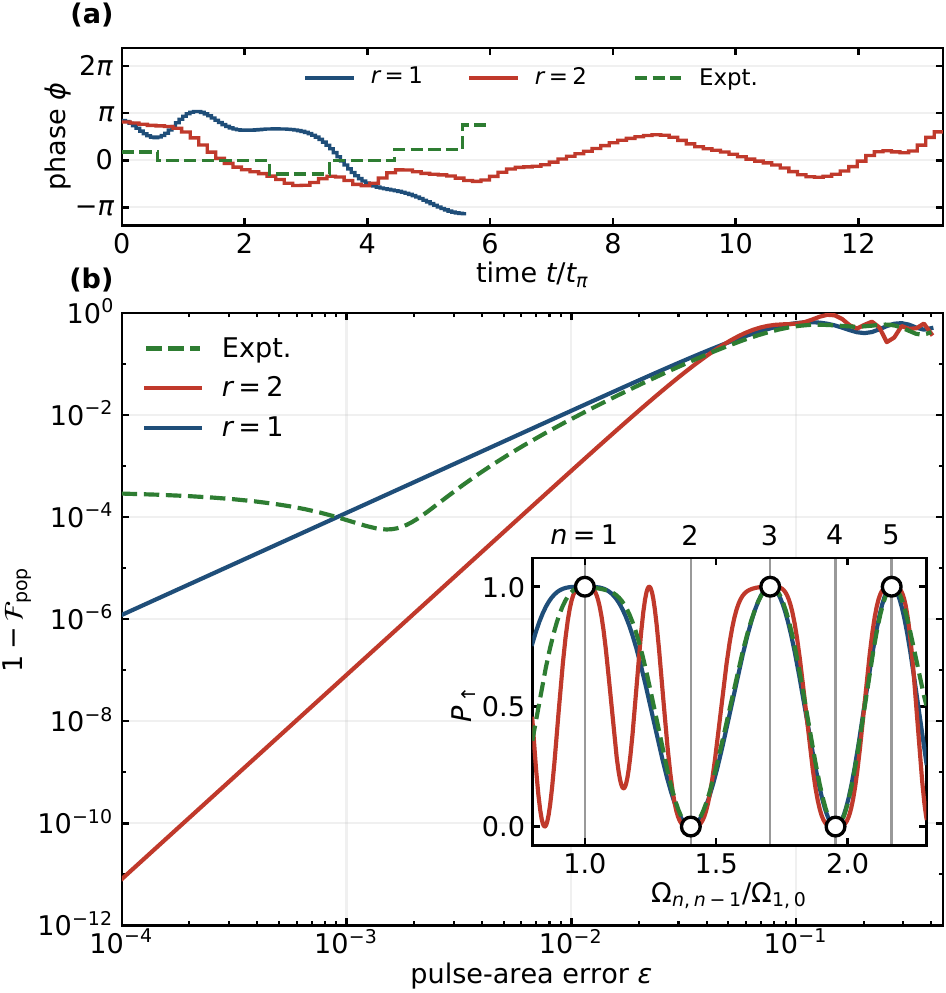}
    \caption{Population-only sequences composed of 96 segments ($N=96$) and optimized up to occupation 5 ($M = 5$). Depicted are sequences for robustness order $r = 1$ ($T = 5.6\,t_\pi$), $r = 2$ ($T = 13.4\,t_\pi$), and the experimental sequence (Expt.), which has six segments of unequal duration ($T = 5.9\,t_\pi$, Sec.~\ref{sec:experiment}).  (a) Phase $\phi$ of each segment against time. (b) Inset: flip probability $P_\uparrow=|\beta|^2$ against relative coupling $\Omega_{n,n-1}/\Omega_{1,0}$.  Vertical lines mark the Fock states $n$, where $P_\uparrow$ must alternate between one and zero (circles).  Higher $r$ flattens the response there.  Main panel: mean wrong-outcome probability $1-\mathcal{F}_{\rm pop}$~\eqref{eq:F_pop}, against a common fractional error $\epsilon$ in the pulse area.}
    \label{fig:poponly}
\end{figure}

We now define the fidelity metric and robustness conditions for population-only sequences, and describe their experimental implementation.  

As the figure of merit in the design optimization of a population-only mapping, we use the mean probability of the theoretical correct outcome over the design range,
\begin{equation}\label{eq:F_pop}
    \mathcal F_{\rm pop}=1-\frac1M\sum_{n=1}^{M}p_n^{\rm wrong},
\end{equation}
with $p_n^{\rm wrong}=|\beta_n|^2$ at even nodes and $|\alpha_n|^2$ at odd nodes.  We find pulse sequences that make $\mathcal{F}_{\rm pop}$ arbitrarily close to $1$ in the absence of errors. 

To account for errors in execution, we design the sequences with additional constraints to enforce robustness. For population-only mappings, robustness of order $r$ requires the amplitude of the wrong outcome, $\beta_n$ at even nodes and $\alpha_n$ at odd nodes, to vanish together with its first $r-1$ derivatives with respect to $\epsilon$,
\begin{equation}\label{eq:rob_pop}
    \partial_\epsilon^{\,k}\beta_n\big|_{0}=0\ \ (n\ \mathrm{even}),\qquad
    \partial_\epsilon^{\,k}\alpha_n\big|_{0}=0\ \ (n\ \mathrm{odd}),
\end{equation}
for $k=0,\dots,r-1$, so that the wrong-outcome probability, $|\beta_n|^2$ at even nodes and $|\alpha_n|^2$ at odd nodes, is $O(\epsilon^{2r})$~\footnote{The wrong-outcome probability is quadratic in the wrong-outcome amplitude, so the mapping conditions alone ($r=1$) already make it $O(\epsilon^2)$.}. 
Equation~\eqref{eq:rob_pop} imposes $2r$ real conditions at each of the $M$ design nodes, or $2rM$ in total.  For $r=1$ these are the mapping conditions~\eqref{eq:parity_requirements} themselves. 

After preparation in $\ket{\downarrow}$ and application of the sequence, the spin-flip probability within $\mathcal{S}_n$ is $P_\uparrow=|\beta_n|^2$, and the corresponding parity signal is $\langle \hat \Pi_\text{meas} \rangle = 1-2P_\uparrow$.  For an ideal mapping, the parity equals $(-1)^n$ at the design nodes.  Figure~\ref{fig:poponly} shows the sequences, their flip probability and the resulting insensitivity to pulse-area error for $r=1$ and $r=2$.  We find these sequences numerically, as described in Sec.~\ref{sec:synthesis}.
\subsection{Experimental demonstration}\label{sec:experiment}

The experimental demonstration was carried out on the Gold quantum computing system at the Duke Quantum Center~\cite{Kozhanov_23}. 
The parity measurement is implemented on a radial motional mode of a single $^{171}\mathrm{Yb}^{+}$ ion at frequency $\omega=2\pi\times2.4$~MHz.  We encode the qubit in the $^2S_{1/2}$ hyperfine clock states, $\ket{\downarrow}\equiv\ket{F=0,m_F=0}$ and $\ket{\uparrow}\equiv\ket{F=1,m_F=0}$, and drive the sidebands with counter-propagating $355$~nm Raman beams.  The mode Lamb-Dicke parameter is $\eta=0.12$ with $t_\pi=24~\mu\mathrm{s}$ for the RSB.

Each experimental shot proceeds as follows.  We cool the mode by pulsed resolved-sideband cooling and optically pump the spin to $\ket{\downarrow}$.  We then prepare the Fock state $\ket{\downarrow,n}$ by $n$ repetitions of a blue-sideband $\pi$ pulse followed by a microwave carrier $\pi$ pulse~\cite{Meekhof_1996}.  We apply the parity pulse sequence on the red sideband, and read out the spin by state-dependent fluorescence, in which $\ket{\uparrow}$ is the bright state.  The independently measured spin-preparation and detection errors are $0.2\%$ for $\ket{\downarrow}$ and $0.5\%$ for $\ket{\uparrow}$~\cite{Yu_2025}.

To model motional heating during the Fock-state preparation and the parity pulse, we independently measure the heating rate from the asymmetry of the red and blue sidebands after a variable wait following cooling.  We obtain $\dot{\bar n}=83\pm7$~quanta/s and an initial occupation $\bar n_0=0.031\pm0.011$ (App.~\ref{appendix:experiment}).  We use these measured values in the simulations below, without fitting parameters to the parity data.

\subsubsection{Fock-state characterization}\label{sec:fock_preparation}

\begin{figure}
    \centering
    \includegraphics[width=1\linewidth]{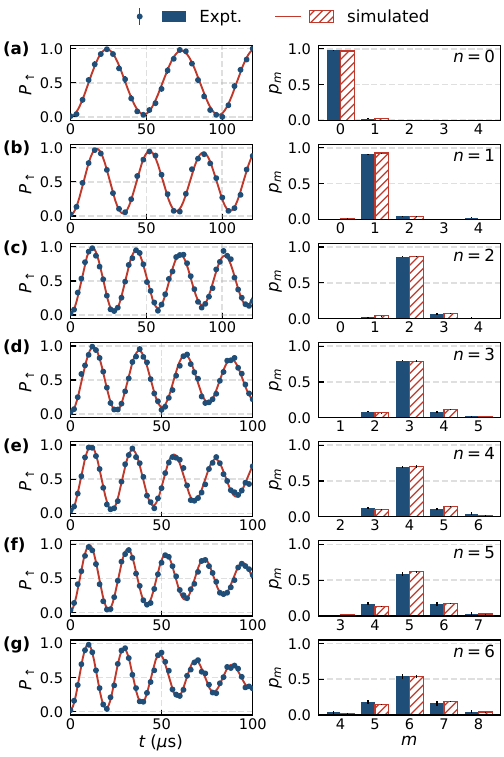}
    \caption{Blue-sideband oscillations and Fock-state populations $p_m$ after the preparation of each $\ket{\downarrow,n}$, for (a)--(g) $n=0$ to $6$.  Left: measured $P_\uparrow$ (blue points), with binomial error bars, and simulation of the preparation and the oscillations with motional heating at the measured rate (red lines).  Right: fits of Fock-state mixtures to the measured oscillations (solid blue bars), with error bars from binomial resampling, and simulation of the preparation with motional heating at the measured rate (hatched red bars), with error bars from the one-sigma uncertainty of the heating rate.}
    \label{fig:populations}
\end{figure}

To characterize the prepared Fock state, we measure blue-sideband Rabi oscillations [Fig.~\ref{fig:populations} (left)].
Due to experimental imperfections, each oscillation is that of a mixture of Fock states
from which we extract the populations after the preparation~\cite{Wineland_Monroe_RevModPhys, Meekhof_1996}.
During Fock-state preparation (e.g.~$1.1$~ms for $n=6$), motional heating transfers population to the neighboring Fock states.  We model the heating as the coupling of the mode to a high-temperature reservoir using a master equation~\cite{Turchette_heating_2000, Turchette_engineered_reservoir}.
A simulation of the preparation with the independently measured heating rate $\dot{\bar n}$ with no free parameters closely reproduces the experimentally measured populations (Fig.~\ref{fig:populations}).

\subsubsection{Measured parity response}\label{sec:parity_comb}
\begin{figure}
    \centering
    \includegraphics[width=1\linewidth]{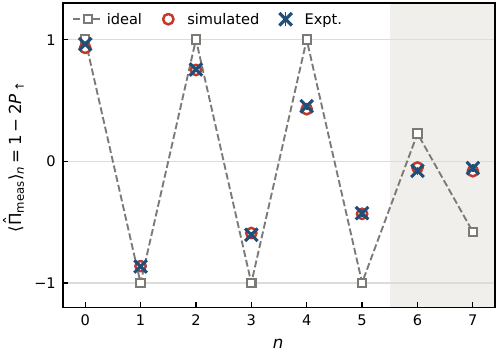}
    \caption{Measured parity $\langle\hat\Pi_{\mathrm{meas}}\rangle_n$ with the $N=6$ experimental sequence applied to prepared Fock states (crosses).  Binomial sampling error bars are smaller than the symbols.  Squares show the ideal response of the sequence.  Circles show a simulation with motional heating at the measured rate during the Fock-state preparation and the pulse (App.~\ref{appendix:experiment}).  Shading marks $n>M = 5$.}
    \label{fig:comb}
\end{figure}
The population-only sequence used in this experiment is the six-segment sequence shown in Fig.~\ref{fig:poponly}, with design range $M=5$ and total duration $T=5.9\,t_\pi=144~\mu$s.  Unlike the equal-segment sequences of Sec.~\ref{sec:synthesis}, its segments have independent durations, and it satisfies~\eqref{eq:parity_requirements} only approximately, with a population infidelity $1-\mathcal F_{\rm pop}=3\times10^{-4}$.  The small number of phase jumps suits our control hardware better than the lengthy optimal sequences.

We show the parity measurement results in Fig.~\ref{fig:comb}.  Within the design range, the measured response alternates with parity, forming a parity comb whose contrast decreases with $n$.  For $n>M$, the pulse is unconstrained and its ideal response no longer follows the alternating parity pattern.
The experimentally measured parity comb includes Fock-state preparation and readout errors.

To account for heating-induced changes in the motional populations during both Fock-state preparation and parity mapping, we simulate both stages using the independently measured heating rate and initial thermal occupation, and the results agree closely with the measured parity [Fig.~\ref{fig:comb}].  This agreement supports motional heating as the main limitation of the measured contrast under the present experimental conditions.   Smaller contributions from spin-preparation and readout errors, residual off-resonant couplings, and imperfect pulse control are neglected in the simulation.

\section{Phase-preserving mappings}\label{sec:phasepres}

\begin{figure}
    \centering
    \includegraphics[width=1\linewidth]{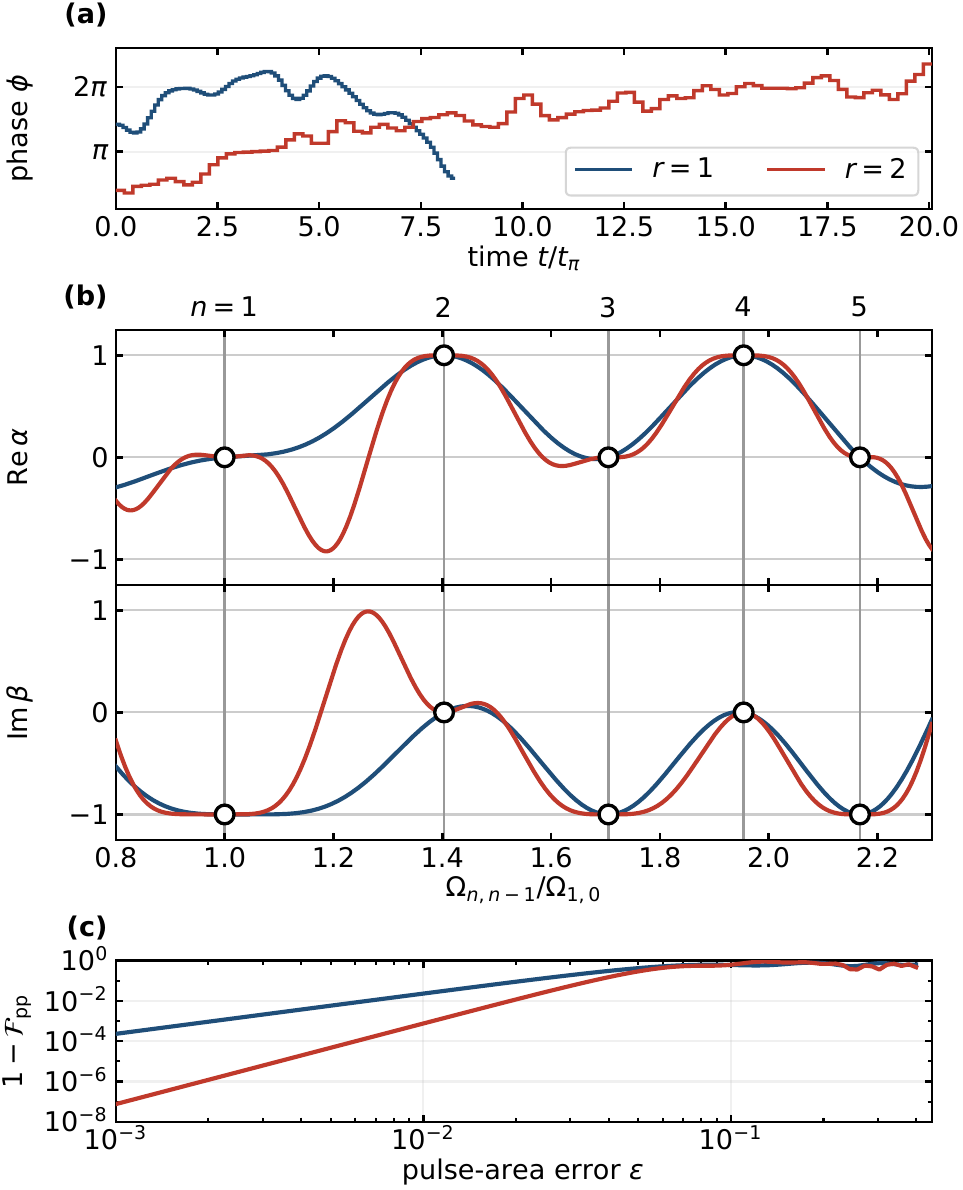}
    \caption{Phase-preserving sequences composed of 96 segments ($N=96$) and optimized up to occupation 5 ($M=5$).  Depicted are sequences for robustness order $r=1$ ($T=8.3\,t_\pi$) and $r=2$ ($T=20.1\,t_\pi$).  (a) Phase $\phi$ of each segment against time. (b) $\mathrm{Re}\,\alpha$ (top) and $\mathrm{Im}\,\beta$ (bottom) against relative coupling $\Omega_{n,n-1}/\Omega_{1,0}$.  Vertical lines mark the Fock states $n$, and circles the target values.  $\mathrm{Re}\,\alpha$ is fixed to one at even $n$ and $\mathrm{Im}\,\beta$ to $-1$ at odd $n$. Higher $r$ flattens the response at the design nodes.  (c) Mean subspace infidelity $1-\mathcal F_{\rm pp}$~\eqref{eq:F_U}, against a common fractional error $\epsilon$ in the pulse area.}
    \label{fig:phasepres}
\end{figure}

Unlike population-only mappings, coherent parity filtering also requires control of the phases in the conditional motional state (Fig.~\ref{fig:classes}).  
In our red-sideband implementation, the even outcome is dark and retains the ideal even-parity projection.  The odd branch removes one phonon, and fluorescence recoil subsequently scrambles the motional state on this bright outcome.  
The mapping could conversely preserve the odd outcome by applying the same pulse on the blue sideband instead, which leaves $\ket{\downarrow,n}$ unchanged for odd $n$ and flips it to $\ket{\uparrow,n+1}$ for even $n$.  Equivalently, carrier $\pi$ pulses before and after the red-sideband mapping interchange these roles.  In both cases the design range becomes $0\leq n\leq M-1$.

Phase-preserving mappings fix the $M$ remaining phases, $\zeta_n$ and $\arg\beta_n$, of Sec.~\ref{sec:mapping}.  
In terms of the response matrix, the pulse must satisfy $\hat U_n=\hat T_n$ with
\begin{equation}
\hat T_n=\begin{cases}\hat 1,& n\ \text{even},\\[2pt] -i\hat\sigma_x,& n\ \text{odd},\end{cases}
\qquad 1\le n\le M.
\label{eq:targets}
\end{equation}
In terms of the entries of the response matrix, the target is $\alpha_n=1$ at even nodes and $\beta_n=-i$ at odd nodes, and by unitarity the other entry vanishes there.  A phase-preserving sequence therefore satisfies the population-only conditions~\eqref{eq:parity_requirements}, with one further real condition per node fixing the phase.  The action on the design subspace is then $\hat U_\Pi=\ket{\downarrow,0}\bra{\downarrow,0}\oplus\bigoplus_{n=1}^M\hat T_n$.

Robustness of order $r$ for a phase-preserving mapping requires
\begin{equation}\label{eq:robust}
    \partial_\epsilon^{\,k}\big[\hat U_n-\hat T_n\big]\Big|_{0} = 0, \qquad k = 0,\dots, r-1,
\end{equation}
at every node, so that the unitary error scales as $\mathcal{O}(\epsilon^r)$ and the
infidelity as $\mathcal{O}(\epsilon^{2r})$.  There are three real conditions per node per order, or $3rM$ in total, of which $2rM$ are the population-only conditions~\eqref{eq:rob_pop}.

As the figure of merit of a phase-preserving sequence we use the mean subspace fidelity~\footnote{This subspace-averaged fidelity cannot distinguish $\hat U_n$ from $-\hat U_n$.  We therefore check separately that each response has the target sign relative to the unchanged amplitude of $\ket{\downarrow,0}$.  }
\begin{equation}\label{eq:F_U}
    \mathcal F_{\rm pp}=\frac1M\sum_{n=1}^{M}\Big|\tfrac12\Tr\big(\hat T_n^\dagger\hat U_n\big)\Big|^2.
\end{equation}
Figure~\ref{fig:phasepres} shows the sequences, the two constrained components $\operatorname{Re}\alpha$ and $\operatorname{Im}\beta$, and the pulse-area response.  These sequences are found as described in Sec.~\ref{sec:synthesis} by maximizing~\eqref{eq:F_U}.  
 
In our current setup, heating at the measured rate alone limits the motional coherence of superpositions extending to $n=5$ to about 2~ms~\footnote{Under~\eqref{eq:heating}, the coherence $\rho_{mn}$ between Fock states $\ket m$ and $\ket n$ initially decays at the rate $(m+n+1)\dot{\bar n}$.  Integrating~\eqref{eq:heating} at $\dot{\bar n}=83$~quanta/s gives $1/e$ decay times between $1.8$~ms for $(m,n)=(4,5)$ and $2.2$~ms for $(m,n)=(0,5)$.}, comparable to the combined duration of state preparation, mapping and tomography, and we therefore do not implement the phase-preserving sequences here.  However, the mapping itself is short compared with the motional coherence times of tens of milliseconds and heating times of seconds demonstrated in other trapped-ion systems~\cite{Menon_2026, Schindler_2022, Brucke_2026}, so we expect high-fidelity phase-preserving mappings to be within reach of today's experiments.

\section{Quantum speed limit}\label{sec:speed}

\begin{figure}
    \centering
    \includegraphics[width=1\linewidth]{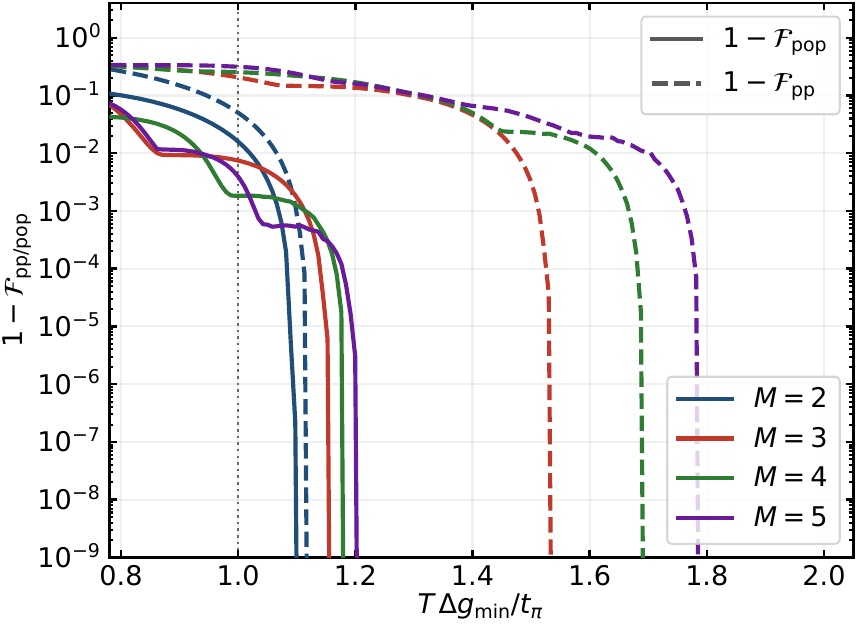}
    \caption{Optimized infidelity of population-only ($1-\mathcal F_{\rm pop}$) and phase-preserving ($1-\mathcal F_{\rm pp}$) sequences versus pulse duration at $r=1$, for design ranges $M=2$--$5$.  Durations are in units of the lower bound~\eqref{eq:Tmin}, marked by the dotted vertical line.  Each class has a threshold above which the search finds exact sequences.}
    \label{fig:cliff}
\end{figure}

Shorter pulse sequences are desirable because they are less exposed to motional heating, dephasing and control noise during the mapping.  The minimum duration of a quantum operation is set by the quantum speed limit~\cite{Mandelstam_1945, Margolus_1998, Deffner_2017, Tan_2025_displacement_sensing}.  We find a limit that applies to both population-only and phase-preserving mappings.  The population-only mappings approach the bound quite closely. We observe that the phase-preserving mappings are further from the speed limit; however we do not derive a second, slower, speed limit for them.

A parity mapping must send adjacent Fock states to opposite spin states, which are only distinguishable through their different couplings.  We represent the pair of states in $\mathcal S_n$ on their own Bloch sphere, with $\ket{\downarrow,n}$ at $+\hat{\mathbf z}$ and $\ket{\uparrow,n-1}$ at $-\hat{\mathbf z}$.  Each Bloch vector starts at $+\hat{\mathbf z}$, and both population-only and phase-preserving mappings end with the Bloch vector
\begin{equation}
\mathbf s_n=(-1)^n\,\hat{\mathbf z},
\qquad
1\leq n\leq M.
\end{equation}
We denote the angle between the Bloch vectors of adjacent design nodes after segment $j$ as $\Theta_j$, so that initially $\Theta_0=0$ and at the end of the sequence $\Theta_N=\pi$.

In segment $j$, adjacent subspaces $\mathcal S_n$ and $\mathcal S_{n+1}$ rotate about the same axis, but through different angles. 
The segment can thus be viewed in two steps. 
First, $R_{\phi_j}(a_jg_n)$ acts on both subspaces and leaves the angle between them unchanged.  
Second, $R_{\phi_j}(a_j\Delta g_n)$ acts on $\mathcal S_{n+1}$ alone with $\Delta g_n=g_{n+1}-g_n>0$.
The triangle inequality on the sphere gives
\begin{equation}
\Theta_j\leq\Theta_{j-1}+a_j\Delta g_n.
\end{equation}
Summing over all segments, with $\sum_ja_j=\Omega_{1,0}T$,
\begin{equation}
\pi=\Theta_N\leq\Delta g_n\sum_{j=1}^{N}a_j=\Omega_{1,0}\,\Delta g_n\,T.
\end{equation}
This inequality holds for any choice of phases, resulting in a constraint on the total duration of the pulse sequence
\begin{equation}
T\geq T_{\min}=\frac{t_\pi}{\Delta g_{\min}}=\frac{\pi}{\Omega_{1,0}\Delta g_{\min}}
\label{eq:Tmin}
\end{equation}
where $\Delta g_{\min}=\min_{1\leq n<M}\Delta g_n=g_M-g_{M-1}$, because $\Delta g_n$ decreases with $n$ over the design ranges considered here.
This result is consistent with the Fourier relation between time and frequency: two oscillations whose frequencies differ by $\Omega_{1,0}\Delta g_n$ need a time $T_{\min}$ to move out of phase by $\pi$.  It can also be understood from the limit for perfectly distinguishing two Hamiltonians.  The Hamiltonians of $\mathcal S_{n+1}$ and $\mathcal S_n$ differ by $(\hbar\Omega_{1,0}\Delta g_n/2)[\cos\phi(t)\,\hat\sigma_x+\sin\phi(t)\,\hat\sigma_y]$, whose eigenvalues are separated by $\Delta E_n=\hbar\Omega_{1,0}\Delta g_n$, so that $T\ge\pi\hbar/\Delta E_n$ for each adjacent pair~\cite{Childs01022000, Aharonov_2002}.  Taking the strongest pairwise constraint gives $T_{\min}=\max_n\pi\hbar/\Delta E_n$.

Figure~\ref{fig:cliff} shows the lowest infidelity found as a function of duration.  Each class has a sharp threshold, below which the optimizer finds no exact solution.  The population-only sequences approach the limit fairly closely.  The phase-preserving pulses are longer, and the difference increases with $M$.  The bound derived here applies to them as well, but we have not derived a tighter one for that class.

\section{Comparison to dispersive parity maps}\label{sec:dispersive}

The quantum speed limit also allows a comparison with dispersive readout at the same carrier Rabi frequency $\Omega\ll\omega$.  A sideband drive detuned by $\delta$ produces, in the Lamb-Dicke regime, the dispersive Hamiltonian $\hat H_{\rm disp}$ of Sec.~\ref{sec:intro} with $\chi=(\eta\Omega)^2/(2\delta)$~\cite{Choi_2026}.  Dispersive parity mapping requires an interaction time $t_{\rm disp}=\pi/|\chi|=2\pi|\delta|/(\eta\Omega)^2$.  In the Lamb-Dicke limit, $g_n=\sqrt n$, and the resonant lower bound becomes $T\geq(\sqrt M+\sqrt{M-1})t_\pi\approx2\sqrt M\,t_\pi$, where $t_\pi\approx\pi/(\eta\Omega)$.  The ratio of the dispersive interaction time to the resonant lower bound is therefore
\begin{equation}
    \frac{t_{\rm disp}}{T_{\min}}\approx\frac{|\delta|}{(\sqrt M\,\eta\Omega)}.
\end{equation}
The dispersive interaction requires $|\delta|\gg\eta\Omega\sqrt{n+1}$ for every populated Fock state $n$ from which it follows that $t_{\rm disp}/T_{\min} \gg 1$.  

For our experiment with $\Omega_{1,0}/2\pi=21$~kHz and $M=5$, the bound~\eqref{eq:Tmin} is $T_{\min}=4.7\,t_\pi=114~\mu$s.  A dispersive drive at a detuning of $2\pi\times0.5$~MHz, ten times $\eta\Omega\sqrt{M+1}=2\pi\times51$~kHz, would take $t_{\rm disp}\approx1.2$~ms.  

Furthermore, outside the Lamb-Dicke limit, the dispersive mapping is not an exact parity map.  First, at finite detuning the drive still exchanges population between $\ket{\uparrow,n}$ and $\ket{\downarrow,n+1}$, with a probability that oscillates with an amplitude of about $(n+1)(\eta\Omega/\delta)^2$ and produces the wrong outcome.
A second error of the dispersive mapping does not depend on $\delta$.  Beyond the Lamb-Dicke approximation the squared couplings $\Omega_{n+1,n}^2$ are not linear in $n$~\eqref{eq:coupling}, so the imprinted phase is not exactly $\pi n$.  With the interaction time chosen to give the correct phase at $n=1$, the phase error at Fock state $n$ is approximately $\pi\eta^2n(n-1)$.  For $\eta=0.12$ and $M=5$, the exact phase error at $n=5$ is $0.95$~rad, a wrong-outcome probability of $0.21$.  A smaller $\eta$ reduces this error but lengthens both mappings in proportion to $1/\eta$.  The resonant sequences use the exact matrix elements and have no such error.

\section{Outlook}\label{sec:outlook}

Our control method also transfers to other spin-oscillator systems with resolved sidebands, such as superconducting qubits coupled to microwave cavities through parametrically driven sideband interactions, where only the couplings $g_n$ change.

Beyond its use in measurement, $\hat U_{\Pi}$ also acts as a useful gate: an $i\mathrm{SWAP}^{\dagger}$ between the spin and the oscillator parity~\cite{Pan_2002, Larsson_2003}.  
To show this, we decompose the Fock number state into two distinct sectors labeled by subscripts m and q, so that $\ket{n = 2m+q}=\ket{m}_{\rm m}\otimes\ket{q}_{\rm q}$, where $q\in\{0,1\}$ is the parity bit.  For the spin sector s, we identify $\ket{\downarrow}=\ket{0}_{\rm s}$ and $\ket{\uparrow}=\ket{1}_{\rm s}$.  Therefore, for pairs in the design range ($2m+2\leq M$),
\begin{equation}
    \hat U_{\Pi}\ket{s}_{\rm s}\ket{m}_{\rm m}\ket{q}_{\rm q}
    =(-i)^{s\oplus q}\ket{q}_{\rm s}\ket{m}_{\rm m}\ket{s}_{\rm q},
\label{eq:iswap_action}
\end{equation}
where $\oplus$ denotes addition modulo two.  The spin and parity bits are exchanged, with a factor $-i$ when they differ, and $m$ is unchanged.  The $i\mathrm{SWAP}^{\dagger}$ gate underlies the multimode joint-parity constructions proposed in App.~\ref{appendix:multimode}.

Applying the phase-preserving mapping twice applies the parity operator $\hat\Pi$ to the oscillator, with a spin-dependent sign:
\begin{equation}
     \hat U_{\Pi}^2=-\hat\sigma_z\otimes\hat\Pi.
\label{eq:double_unitary}
\end{equation}
More generally, replacing the targets~\eqref{eq:targets} with $\hat T_n=\mathrm{diag}(e^{i\theta_n},e^{-i\theta_n})$ gives, for a spin in $\ket{\downarrow}$, a SNAP gate with arbitrary phases $\theta_n$~\cite{Heeres_2015,Krastanov_2015}.

Furthermore, phase-preserving mappings can be combined with Ramsey-type operations to measure the joint parity of $K$ modes, $\hat\Pi_J=\prod_{j=1}^{K}\hat\Pi_j=(-1)^{\sum_j\hat n_j}$, as described in App.~\ref{appendix:multimode}.

Beyond parity, the same subspace-selective control could target other partitions of the Fock ladder.  Related composite-pulse techniques have implemented phonon-number filters~\cite{mallweger2024motional} and threshold measurements for repeated monitoring~\cite{ryan2025}, while ancilla-assisted measurements in circuit QED have realized generalized parity and photon-number filters~\cite{Curtis_2021, Deng_2024}.  
Coherent compositions could similarly generate more general Fock-diagonal gates, multimode number correlations, or repeated syndrome extraction.
Applying the phase-preserving construction to such responses could retain coherence within the selected subspace, enabling measurement-based state preparation and conditional dynamics.

\section*{Acknowledgments}
This work was funded by National Science Foundation under QLCI: Center for Robust Quantum Simulation (OMA-2120757, OMA-2553574). J.M.R. was supported by the Goshaw Fellowship.
Support is also acknowledged from the U.S. Department of Energy, Office of Science, National Quantum Information Science Research Centers, Quantum Systems Accelerator (Award No. DE-SCL0000121) and the National Science Foundation, Software-Tailored Architectures for Quantum Co-Design (STAQ) award (PHY-2325080).

\bibliography{bibliography}

\widetext
\clearpage
\appendix

\section{$K$-mode joint parity}\label{appendix:multimode}
Here we use the $i\mathrm{SWAP}^{\dagger}$ nature of the phase-preserving mapping~\eqref{eq:iswap_action} to construct measurements of the joint parity $\hat\Pi_J$ of multiple modes.  Joint-parity measurements provide direct access to multimode Wigner functions after phase-space displacements~\cite{Gan_2020,Jeon_2025}, and two-mode joint-parity measurements also supply stabilizer checks for repetition cat codes~\cite{Putterman2025}.  We first construct the two-mode measurement and then extend it to arbitrary $K$.

\begin{figure}[h]
    \centering
    \includegraphics[width=1\linewidth]{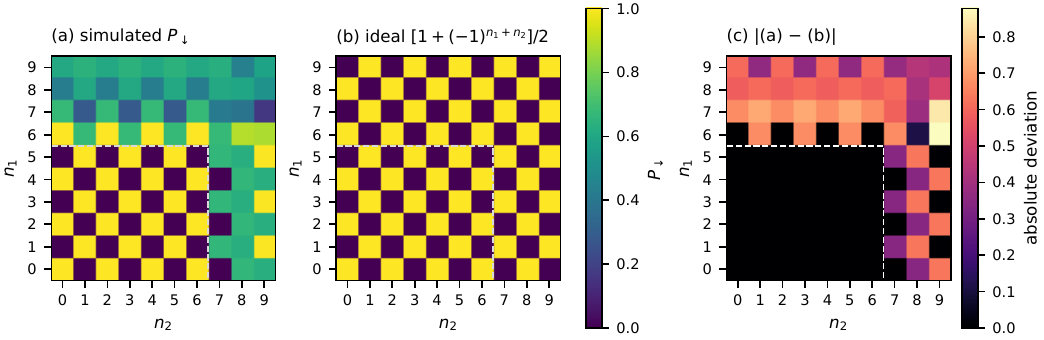}
    \caption{Simulated two-mode joint-parity sequence $\hat{\mathcal{M}}_2$~\eqref{eq:two_mode_mapping} on Fock-state inputs $\ket{\downarrow,n_1,n_2}$.  Both modes use the $M=7$ phase-preserving sequence of Fig.~\ref{fig:classes}, propagated under~\eqref{eq:rsb_hamiltonian} with $\eta_1=\eta_2=0.12$.  (a)~Simulated final spin-down probability $P_\downarrow$.  (b)~Ideal response $P_\downarrow = [1 + (-1)^{n_1+n_2}]/2$, i.e., $\langle \hat\Pi_1 \hat\Pi_2 \rangle = 2P_\downarrow - 1$.  (c)~Absolute deviation between the two.  The valid input range (dashed), $n_1\leq M-2=5$ and $n_2\leq M-1=6$, is smaller for mode 1 because $\hat U^{(1)}$ acts twice.  The simulation omits off-resonant couplings and the Debye-Waller dependence of each mode's coupling on the other mode's phonon-number distribution.}
    \label{fig:two_modes}
\end{figure}
\subsection{Two-mode construction}\label{appendix:two_mode}
Within the design range, the phase-preserving mapping is
\begin{equation}
\hat U_{\Pi}=\ket{\downarrow}\bra{\downarrow}\otimes\hat\Pi_{\rm even}
+\ket{\uparrow}\bra{\uparrow}\otimes\hat\Pi_{\rm odd}
-i\hat\sigma^+\otimes\hat S-i\hat\sigma^-\otimes\hat S^\dagger,
\label{eq:target}
\end{equation}
with $\hat\Pi_{\rm even}=\sum_m\ket{2m}\bra{2m}$, $\hat\Pi_{\rm odd}=\sum_m\ket{2m+1}\bra{2m+1}$, $\hat\sigma^+ = \ket{\uparrow}\bra{\downarrow}$, $\hat\sigma^- = \ket{\downarrow}\bra{\uparrow}$, and $\hat S=\sum_m\ket{2m}\bra{2m+1}$, so that $\hat U_{\Pi}\ket{\downarrow,2m}=\ket{\downarrow,2m}$ and $\hat U_{\Pi}\ket{\downarrow,2m+1}=-i\ket{\uparrow,2m}$.

Let $\hat U^{(j)}$ denote $\hat U_{\Pi}$ acting on mode $j$ and trivially on the other modes.  For mode $j$, we write the two sectors of~\eqref{eq:iswap_action} together as $\ket{m,q}_j\equiv\ket{m}_{\rm m}\ket{q}_{\rm q}$.  In this notation,~\eqref{eq:iswap_action} becomes
\begin{equation}
    \hat U^{(j)}\ket{s}_{\rm s}\ket{m,q}_j=(-i)^{s\oplus q}\ket{q}_{\rm s}\ket{m,s}_j.
\label{eq:parity_swap}
\end{equation}
We use the three-pulse sequence
\begin{equation}
    \hat W_{12}
    =
    \hat U^{(1)}\hat U^{(2)}\hat U^{(1)},
\label{eq:W12}
\end{equation}
where the rightmost operator acts first.  Its complete action is
\begin{align}
    &\ket{s}_{\rm s}
    \ket{m_1,q_1}_1
    \ket{m_2,q_2}_2
    \nonumber\\
    &\quad
    \xrightarrow{\ \hat U^{(1)}\ }
    (-i)^{s\oplus q_1}
    \ket{q_1}_{\rm s}
    \ket{m_1,s}_1
    \ket{m_2,q_2}_2
    \nonumber\\
    &\quad
    \xrightarrow{\ \hat U^{(2)}\ }
    (-i)^{(s\oplus q_1)+(q_1\oplus q_2)}
    \ket{q_2}_{\rm s}
    \ket{m_1,s}_1
    \ket{m_2,q_1}_2
    \nonumber\\
    &\quad
    \xrightarrow{\ \hat U^{(1)}\ }
    (-i)^E
    \ket{s}_{\rm s}
    \ket{m_1,q_2}_1
    \ket{m_2,q_1}_2,
\label{eq:W12_action}
\end{align}
where
\begin{equation}
    E
    =
    (s\oplus q_1)
    +(q_1\oplus q_2)
    +(q_2\oplus s).
\label{eq:W12_phase}
\end{equation}
The sequence restores the initial spin bit and exchanges the parity bits of the two modes, for inputs with $n_j=2m_j+q_j$ phonons in mode $j$, $0\leq n_1\leq M-2$ and $0\leq n_2\leq M-1$.

From~\eqref{eq:W12_action} and~\eqref{eq:W12_phase}, $\hat W_{12}$ applies $(-1)^{q+1}\hat\sigma_z$ to the spin for equal mode parities, $q_1=q_2=q$, and a spin-independent sign $-1$ for unequal mode parities.  A Ramsey sequence converts this parity-dependent phase into a spin flip.  Let $\hat R$ be a carrier $\pi/2$ rotation that does not depend on the motional state, such as a microwave pulse
\begin{equation}
    \hat R
    =
    \exp\left(-i\frac{\pi}{4}\hat\sigma_x\right).
\label{eq:Ramsey_rotation}
\end{equation}
Since $\hat R\hat\sigma_z\hat R=\hat\sigma_z$ and $-\hat R^2=i\hat\sigma_x$, the two-mode joint-parity measurement
\begin{equation}
    \hat{\mathcal M}_2
    =
    \hat R\hat U^{(1)}\hat U^{(2)}\hat U^{(1)}\hat R
\label{eq:two_mode_mapping}
\end{equation}
leaves the spin population unchanged for equal mode parities and flips it for unequal mode parities.  For a spin initialized in $\ket{\downarrow}$, the four parity sectors transform as
\begin{align}
    \ket{\downarrow}_{\rm s}\ket{m_1,0}_1\ket{m_2,0}_2
    &\longmapsto
    \ket{\downarrow}_{\rm s}\ket{m_1,0}_1\ket{m_2,0}_2,
    \nonumber\\
    \ket{\downarrow}_{\rm s}\ket{m_1,0}_1\ket{m_2,1}_2
    &\longmapsto
    i\ket{\uparrow}_{\rm s}\ket{m_1,1}_1\ket{m_2,0}_2,
    \nonumber\\
    \ket{\downarrow}_{\rm s}\ket{m_1,1}_1\ket{m_2,0}_2
    &\longmapsto
    i\ket{\uparrow}_{\rm s}\ket{m_1,0}_1\ket{m_2,1}_2,
    \nonumber\\
    \ket{\downarrow}_{\rm s}\ket{m_1,1}_1\ket{m_2,1}_2
    &\longmapsto
    -\ket{\downarrow}_{\rm s}\ket{m_1,1}_1\ket{m_2,1}_2.
\label{eq:two_mode_action}
\end{align}
The final spin therefore records the joint parity of the two modes, as shown in Fig.~\ref{fig:two_modes}.  In practice, the carrier light shift during the sideband pulses also rotates the spin phase, and the phase of the second $\hat R$ must compensate it.  
\subsection{Extension to $K$ modes}\label{appendix:K_mode}
For $K$ modes, we use the pair operation $\hat W_{ij}=\hat U^{(i)}\hat U^{(j)}\hat U^{(i)}$, which acts as
\begin{equation}
 \hat W_{ij}=
 \begin{cases}
  (-1)^{q+1}\hat\sigma_z,&q_i=q_j=q,\\
  -\hat X_{ij},&q_i\ne q_j,
 \end{cases}
 \label{eq:Wpair}
\end{equation}
where $\hat X_{ij}$ exchanges the parity bits of modes $i$ and $j$.  For either incoming spin state, $\hat R\hat W_{ij}\hat R$ adds $q_i\oplus q_j$ to the spin bit, so for even $K = 2P$ the $K$-mode joint-parity measurement is a product of pair operations,
\begin{equation}
 \hat{\mathcal M}_K=
 \prod_{p=1}^{P}\hat R\hat W_{2p-1,2p}\hat R,
 \qquad s_{\rm out}=s_{\rm in}\oplus\bigoplus_{j=1}^{K}q_j.
 \label{eq:MK}
\end{equation}
For odd $K$, we first apply $\hat U^{(K)}$ (which transfers $q_K$ to the spin) and then apply $\hat{\mathcal M}_{K-1}$.

This sequence measures the joint parity but also changes the motional state.  For even $K$, a sequence that also preserves the motional state applies $\hat W=\prod_{p=1}^{P}\hat W_{2p-1,2p}$ inside a single Ramsey pair, followed by a second $\hat W$.  From~\eqref{eq:Wpair}, $\hat W^2=\hat 1$ and $\hat W\hat\sigma_x\hat W=(-1)^P\hat\sigma_x\hat\Pi_J$.  With $\hat R=(\hat 1_s-i\hat\sigma_x)/\sqrt2$,
\begin{equation}
 \hat W\hat R\hat W\hat R
 =\hat 1_s\otimes\frac{\hat 1_J-(-1)^P\hat\Pi_J}{2}
 -i\hat\sigma_x\otimes\frac{\hat 1_J+(-1)^P\hat\Pi_J}{2}.
 \label{eq:QK}
\end{equation}
This sequence flips the spin when $(-1)^P\hat\Pi_J=+1$ and leaves each conditional motional state in the joint-parity projection of the input.


\clearpage

\section{Off-resonant coupling}\label{appendix:off_resonant_coupling}

The pulse sequences derived in the main text are found using the red-sideband Hamiltonian~\eqref{eq:rsb_hamiltonian}.  This approximation holds where $\Omega \ll \omega$ and therefore off-resonant couplings to other levels can be neglected.  In our experiment $\Omega/\omega=0.07$, so these couplings are small but not negligible.  Here, we simulate the parity pulse sequences with the full Hamiltonian for various coupling strengths $\Omega$ to quantify this effect.  In the interaction picture of the spin and the motion, the full atom-light Hamiltonian is
\begin{equation}\label{eq:full_Hamiltonian}
    \hat H_I(t) = \frac{\hbar}{2}\Omega\, e^{i\eta(\hat a e^{-i\omega t} + \hat a^\dagger e^{i\omega t})}\hat \sigma^+ e^{i\phi(t)}e^{-i\Delta t } + \text{h.c.}
\end{equation}
We include a detuning term $\Delta = \omega_L - \omega_A$ where $\omega_L$ is the laser frequency and $\omega_A$ is the atomic transition frequency.  Unlike~\eqref{eq:rsb_hamiltonian}, the full Hamiltonian also includes light shifts~\cite{roos_thesis}, which must be taken into account when applying the pulse sequence.  Note that the Hamiltonian~\eqref{eq:rsb_hamiltonian} is the $\Delta = -\omega$, rotating-wave limit of~\eqref{eq:full_Hamiltonian}, up to a phase.  We use the Lamb-Dicke parameter and the trap frequency of the experiment.

\begin{figure}[b]
    \centering
    \includegraphics[width=0.8\linewidth]{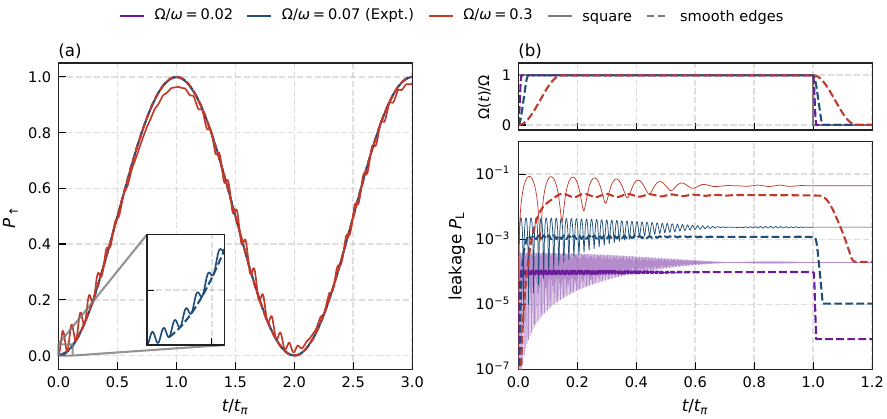}
    \caption{A red-sideband pulse on $\ket{\downarrow,1}$, simulated with~\eqref{eq:full_Hamiltonian}, for a square pulse (solid) and for a Tukey-window pulse with smooth edges (dashed). (a) Spin-up probability at the drive strength of the experiment, $\Omega/\omega=0.07$, and at $\Omega/\omega=0.3$, against time in units of the $\pi$ time $t_\pi$ of each. For the smooth pulse, each point is the state after a complete pulse with the area of the square pulse of that duration, so its curve starts at the area of the two edges. Inset: $0\le t/t_\pi\le0.12$ and $0\le P_\uparrow\le0.04$ at $\Omega/\omega=0.07$.  (b) Top: pulse envelope $\Omega(t)/\Omega$. The smooth edges last two trap periods, a larger fraction of $t_\pi$ at a stronger drive. Bottom: leakage $P_{\rm L}$, the population outside the driven pair $\{\ket{\downarrow,1},\ket{\uparrow,0}\}$, which only the off-resonant couplings excite, during a $\pi$ pulse at three drive strengths, against time in units of $t_\pi$.}
    \label{fig:RSB_flop}
\end{figure}

We illustrate the role of off-resonant coupling in Fig.~\ref{fig:RSB_flop} where we simulate a red-sideband Rabi oscillation with constant-amplitude pulses.  As the Rabi frequency is increased, the oscillation develops a smaller faster superposed oscillation, representing the off-resonant carrier coupling~\cite{Steane_2000, Roos_2008}; at the drive strength of the experiment it is small [Fig.~\ref{fig:RSB_flop}(a), inset].  The population outside the driven pair, which we call the leakage $P_{\rm L}$, is shown in Fig.~\ref{fig:RSB_flop}(b).  This effect can be reduced by the use of a window function~\cite{Roos_2008, Ballance_2016}.  We simulate a Tukey window~\cite{Morong_PRX}, in which the amplitude rises as $\sin^2$ over two trap periods, stays
constant, and falls in the same way [Fig.~\ref{fig:RSB_flop}(b), top].  We show the resulting Rabi oscillation in Fig.~\ref{fig:RSB_flop} (dashed lines).  This smooth pulse leaves far less leakage when the pulse is ramped down, as shown in Fig.~\ref{fig:RSB_flop}(b).  For this reason, the smooth pulse reaches full contrast at the $\pi$ time in Fig.~\ref{fig:RSB_flop}(a), which shows the state after each pulse, whereas the square pulse falls short because of the population it leaves behind.  Note that a sudden change of the laser phase disturbs the carrier in the same way as a pulse edge.

\begin{figure*}[h]
    \centering
    \includegraphics[width=0.9\linewidth]{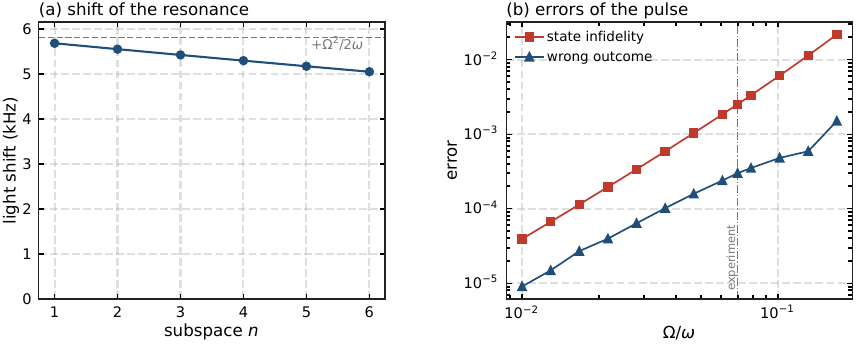}
    \caption{Effect of the off-resonant couplings.  (a)~Shift of the sideband resonance of $\mathcal S_n$, at the drive strength of the experiment.  Dashed line: the carrier shift $+\Omega^2/2\omega$.  (b)~Errors of the $r=1$ phase-preserving sequence of Fig.~\ref{fig:phasepres} with a Tukey window on every segment, against $\Omega/\omega$.  Squares: infidelity of the motional state after the even outcome, for the worst input in the even part of the design range.  Triangles: largest wrong-outcome probability in the design range.  The vertical line marks the experiment.  At the drive strength of the experiment, the largest wrong-outcome probability is $3.0\times 10^{-4}$ and the worst-case state infidelity $2.5\times 10^{-3}$, both well below the heating-induced error of Sec.~\ref{sec:experiment}.}
    \label{fig:light_shifts}
\end{figure*}

We have seen that smooth pulses reduce off-resonant leakage.  However, a light shift remains~\cite{roos_thesis, Steane_2000, SchmidtKaler_2003}.  We calculate it by diagonalizing~\eqref{eq:full_Hamiltonian}.  The sideband resonance shifts by about $+\Omega^2/2\omega$ [Fig.~\ref{fig:light_shifts}(a)].  For $n=1$, we calculate a resonance shift $\delta\omega/(2\pi)=+5.7$~kHz.  In the experiment, the drive frequency is tuned to include this shift.  The pulse design neglects the $n$-dependent part of the shift.  Amplitude-modulated pulses have an amplitude-dependent light shift, which can be canceled with an additional light field or compensated by frequency-modulation~\cite{Haeffner_2003, SchmidtKaler_2003}.  

Figure~\ref{fig:light_shifts}(b) shows the errors of the $r=1$ phase-preserving sequence of Fig.~\ref{fig:phasepres}, simulated with~\eqref{eq:full_Hamiltonian}, when every segment has the Tukey window described above.  The drive frequency is fixed on the time-averaged $n=1$ resonance.  We plot, as a function of $\Omega/\omega$, the largest wrong-outcome probability over the Fock states of the design range, which is the error of the measurement, and the infidelity of the motional state after the even outcome, for the worst input in the even part of the design range, which is the error when the post-measurement state is used.  The scan stops at $\Omega/\omega=0.2$, above which individual pulse segments become shorter than their two edges.

\clearpage

\section{Experiments}\label{appendix:experiment}

\begin{figure*}[h]
    \centering
    \includegraphics[width=0.6\linewidth]{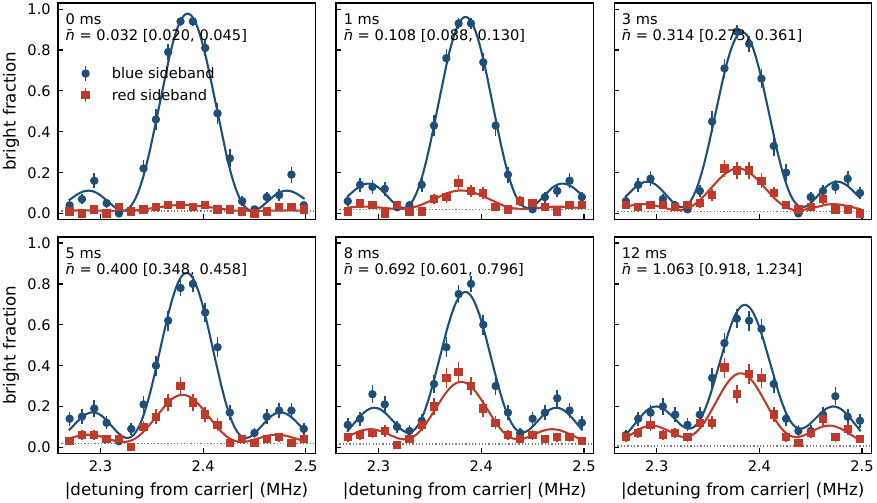}\hfill
    \includegraphics[width=0.36\linewidth]{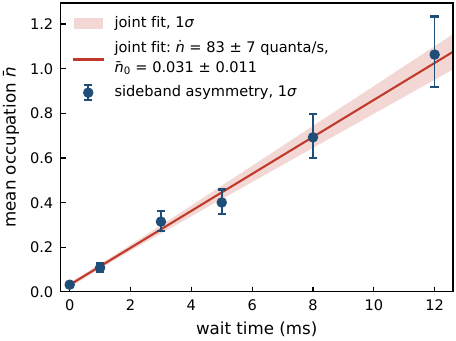}
    \caption{Heating rate measured using sideband asymmetry.  Left: bright fraction after a Raman pulse scanned across the blue (circles) and red (squares) sidebands of the mode, after sideband cooling and a wait of $0$ to $12$~ms.  We use 100 shots per point, with binomial error bars.  The fitted $\bar n$ and its one-sigma interval are given in each panel.  Right: mean occupation against wait time, with the line $\bar n(t)=\bar n_0+\dot{\bar n}t$ from the joint fit of all six scans and its one-sigma band.}
    \label{fig:heating_rate}
\end{figure*}

We perform the experiments in a Phoenix surface trap fabricated by Sandia National Laboratories~\cite{Kozhanov_23, revelle2020phoenixperegrineiontraps}.  We measure the heating rate of the mode from the asymmetry of its red and blue sidebands (Fig.~\ref{fig:heating_rate}).  We model heating during the Fock-state preparation, the Rabi oscillations and the parity pulse with the master equation
\begin{equation}
\dot\rho=\dot{\bar n}\left(\mathcal D[\hat a]\rho+\mathcal D[\hat a^\dagger]\rho\right),\qquad
\mathcal D[\hat c]\rho=\hat c\rho\hat c^\dagger-\tfrac12\{\hat c^\dagger\hat c,\rho\},
\label{eq:heating}
\end{equation}
where $\rho$ is the density matrix of the spin and the mode.  The motion starts in a thermal state with occupation $\bar n_0$, and we assume that the microwave pulses are ideal.

We obtain the populations of Fig.~\ref{fig:populations} (right) by fitting each blue-sideband oscillation $P_\uparrow(t)$ of Fig.~\ref{fig:populations} (left) to the Fock-state mixture
\begin{equation}
P_\uparrow(t)=\sum_m p_m\,\frac{1-\cos(\Omega_{m+1,m}t)}{2},
\label{eq:mixture}
\end{equation}
with $p_m\geq0$ and $\sum_mp_m=1$.

\end{document}